\documentclass[11pt]{amsart}
\usepackage{amsmath, amsthm, amsfonts, amssymb,color}
\usepackage{graphicx}
\graphicspath{{figs-n/}}
\usepackage[top=2cm, bottom=2cm, right=2cm, left=2cm]{geometry}
\usepackage{enumitem}
\usepackage{placeins}
\setlist{topsep=3pt,itemsep=1pt,parsep=0pt}
\setlist[enumerate,1]{label=\textup{(\arabic*)},ref=\arabic*,leftmargin=*,widest=9}
\usepackage{hyperref}
\hypersetup{
	colorlinks,
	citecolor=magenta,
	filecolor=magenta,
	linkcolor=blue,
	urlcolor=black
}
\newenvironment{nouppercase}{
	
	\renewcommand{\uppercasenonmath}[1]{}}{}
\def\R{{\mathbb{R}}}
\def\Z{{\mathbb{Z}}}
\def\C{{\mathbb{C}}}

\def\cA{{\mathcal A}}

\def\tr{{\rm tr}}
\newcommand{\one}{\mathbf{1}}
\newcommand{\Gr}{\mathrm{Gr}}
\def\h{{\mathfrak h}}
\def\hh{{\widehat{\mathfrak h}}}

\newcommand{\Disc}{\operatorname{Disc}}

\newtheorem{theorem}{Theorem}

\theoremstyle{remark}
\newtheorem*{remark}{Remark}
\theoremstyle{plain}
\newtheorem*{steinmann}{Planar Steinmann relations}
\theoremstyle{definition}
\newtheorem*{definition}{Definition}

\begin{document}
\begin{nouppercase}
\title{Maslov dequantization of the Bogomolny equations}
\author{Nick Early}
\begin{abstract}
We compute the Maslov dequantization of the $U(k)$ Bogomolny equations: near a line of Dirac singularities, a solution becomes a honeycomb.  We prove that, for $N$ singularities on the line, the dequantization of each component of the monopole moduli space is a piecewise linear convex function $F$ on the $k$th dilate of the coordinate simplex, and that the charges are recovered from its slopes along the boundary.  We characterize these functions locally, by planar Steinmann relations: the gradient never jumps in two overlapping channels at one point.  We show that each of these functions is glued together from points of many positive tropical Grassmannians, one on each unit hypersimplex of the dilated simplex.  We write down one-parameter deformations of $\mathrm{Gr}_{>0}(k,kN)$, in closed form, which become monopoles when the parameter is continued to the complex coordinate transverse to the line; every component arises in this way, and the Pl\"ucker coordinates vanish at the rates given by $F$.  We count the components by the Pieri rule, without geometric Satake.  The complete proofs will appear in a longer paper.
\end{abstract}
\maketitle
\end{nouppercase}

\section{Introduction}

Scattering amplitudes of Yang--Mills theory are simplest in twistor space \cite{ACCK10}, and so are its monopoles \cite{Hit82}.  For fifteen years, combinatorics and physics have been circling each other.  In 2012 Arkani-Hamed, Bourjaily, Cachazo, Goncharov, Postnikov and Trnka found the amplitudes of planar $\mathcal N=4$ super Yang--Mills theory in the cells of the positive Grassmannian, through Postnikov's plabic graphs and positroids \cite{ABCGPT16,Pos06}.  Arkani-Hamed and Trnka then found a single geometric object behind these amplitudes, the amplituhedron \cite{AT14}, and Arkani-Hamed, Bai and Lam made the idea general in their positive geometries \cite{ABL17}.  The scattering equations of Cachazo, He and Yuan write amplitudes as sums over the solutions of a system of equations on the moduli space of points on the projective line \cite{CHY14}.  Cachazo, Early, Guevara and Mizera generalized them from the line to $\Gr(k,n)$, and this brought the tropical Grassmannian of Speyer and Sturmfels, and its positive part of Speyer and Williams, into scattering amplitudes \cite{SS04,SW05,CEGM19}.  Monopoles are the other objects that twistor space makes simple, and this paper shows that the positive Grassmannian is behind them too.

Following this line of work, I was led to gauge theory in the sense of Kapustin and Witten.  The integer points of the positive tropical Grassmannian correspond to integer tropical linear spaces, and I had long been looking for a path to them.  A comment by Edward Witten on a different point, during a seminar talk I gave at the Institute for Advanced Study, gave me the push I needed, and the path led through intertwiners and representation theory to honeycombs.  In the work of Kapustin and Witten, Dirac singularities of monopoles are 't~Hooft operators, and S-duality predicts that the number of ways $N$ of them can fuse to nothing is the dimension of the space of invariants in the tensor product of their representations \cite{KW07}.  We prove this for the monopole moduli spaces, with each way recorded by a piecewise linear convex function on a simplex.  We write down paths in the positive Grassmannian which, when their parameter is continued to the complex coordinate on the plane orthogonal to the line, become monopoles with Dirac singularities on the line, and every component of the monopole moduli space arises in this way.  In the Maslov dequantization of the Bogomolny equations, each component becomes a convex function on a dilated simplex, and the charges, the component and a Zariski dense family of its solutions can be read from it.

\begin{figure}[htbp]
\centering
\includegraphics[width=0.8\textwidth]{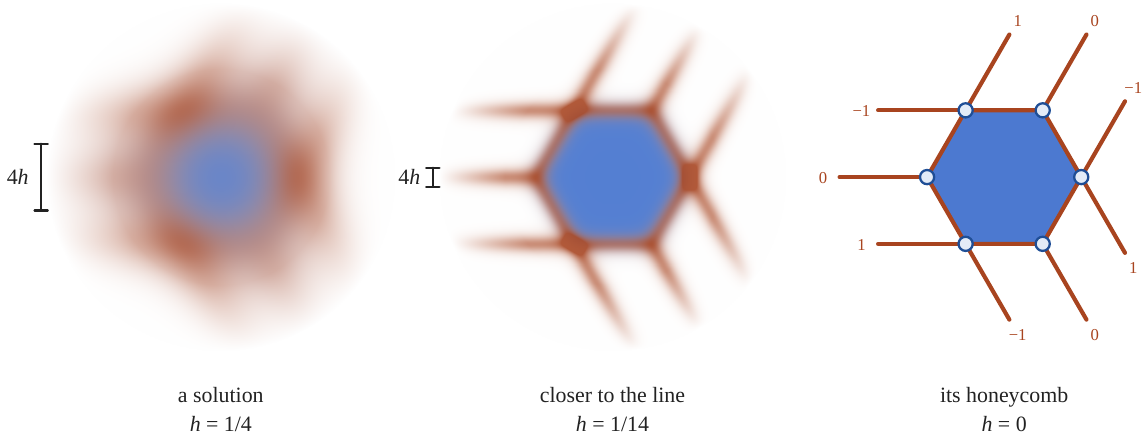}
\caption{A solution becomes a honeycomb.  Each picture is the plane of slopes $w$, for the example of Section~\ref{sec:figs} on the facet of Figure~\ref{fig:bundle}, at one value of $h=1/\log|z|^{-2}$, which tends to $0$ at the line of singularities.  Brown shows where the gradient of the log determinant $L_z$ is changing, blue where it stays near the interior point $(1,1,1)$.  Across a wall the change is spread over a width of about $4h$, in the unit in which neighbouring legs are $1$ apart.  At $h=1/4$ the walls still run together, at $h=1/14$ they have separated, and at $h=0$ they are the weight honeycomb of $F$.  The pictures are computed from $h\log\sum_v e^{(\langle v,w\rangle-F(v))/h}$, the sum over the ten lattice points $v$, which is $L_z$ with every bounded factor in the determinant set to $1$: brown is its Laplacian, with a colour scale for each picture, and blue is the share of $v=(1,1,1)$ in the sum.}
\label{fig:dequant}
\end{figure}

The Bogomolny equations $F_A=\ast d_A\Phi$ for a unitary connection $A$ and a Higgs field $\Phi$ on $\R^3$ are the equations of magnetic monopoles.  We place $N$ Dirac singularities at points $q_1<\cdots<q_N$ on a line $\ell\subset\R^3$.  They cut the line into $N$ arcs, the outer one passing through infinity.  Near $q_s$ the solution looks like $k$ independent Dirac monopoles of charges $\lambda_{s,1}\le\cdots\le\lambda_{s,k}$, and together these numbers form the charge $\lambda_s=(\lambda_{s,1},\ldots,\lambda_{s,k})$ of the singularity, the highest weight of an irreducible representation of $U(k)$.  In a holomorphic parallel frame, with $\tau$ the coordinate along $\ell$ and $z$ a complex coordinate on the orthogonal plane, a solution is one metric $H$, a map to positive hermitian $k\times k$ matrices, with
\[
\partial_\tau\bigl(H^{-1}\partial_\tau H\bigr)+4\,\partial_{\bar z}\bigl(H^{-1}\partial_z H\bigr)=0,
\]
and we fix the frame by asking that $H\to1$ at infinity.  This paper determines what a solution becomes near the line: it becomes a honeycomb (Figure~\ref{fig:dequant}).

The limit is Maslov's dequantization \cite{Mas87,LM98}.  With a small parameter $h>0$, in the role of Planck's constant,
\[
h\log\bigl(e^{a/h}+e^{b/h}\bigr)\longrightarrow\max(a,b)\qquad(h\to0),
\]
so addition becomes the maximum and multiplication becomes addition; Viro's patchworking \cite{Vir01} and Mikhalkin's tropical curves \cite{Mik05} are this limit in algebraic geometry.

We apply it to a solution of the Bogomolny equations.  Take one point above each of the $N$ arcs, all at the same $z$, and let $h=1/\log|z|^{-2}$, which tends to zero as the points approach the line.  Weight the inverse of the metric at the $s$th point by $e^{w_s/h}=|z|^{-2w_s}$, add the $N$ matrices, and take $h$ times the logarithm of the determinant of the sum.  We call the result $L_z(w)$, and we prove that its limit is a convex piecewise linear function of the weights $w$, the Legendre transform $F^*$ of a function $F$ on the dilated simplex (Theorem~\ref{thm:A}).  For $k=1$ the determinant is a sum of exponentials and the theorem is the displayed limit itself.  In the last picture of Figure~\ref{fig:dequant} this limit is linear on each region and bends across the walls, and the walls are the honeycomb.

Why a convex function should appear at all is already visible in Bogomolny's identity.  For $q(a)=\frac12|a|^2$, which is its own Legendre transform,
\[
q(a)+q(b)-\langle a,b\rangle=\tfrac12|a-b|^2\ \ge\ 0,
\]
so the Bogomolny equation $F_A=\ast d_A\Phi$ is the case of equality in the Fenchel--Young inequality for $q$, and the energy bound of a monopole is this inequality.  In the limit, this role is played by the set of pairs $(v,w)$ with $F(v)+F^*(w)=\langle v,w\rangle$, the case of equality in the Fenchel--Young inequality for a convex function $F$ and its Legendre transform $F^*$.  These are the pairs of a point $v$ and a slope $w$ of $F$ there, and they form the graph of the subdifferential of $F$, which we call the honeycomb bundle.

Our main theorem says that the honeycomb bundle of $F$ is the Maslov dequantization of the solution, and that the components of the moduli space are classified by the functions of their generic solutions.  Which functions are these?  For any number of singularities, the function of a generic solution in each component is cyclically convex (Section~\ref{sec:objects}).  This is a local condition on the way the gradient of $F$ jumps: each discontinuity is positive, and no two of them occur together in overlapping planar channels.  We call the second condition the planar Steinmann relations, after the relations that Steinmann found for overlapping channels in quantum field theory.  Here a planar channel divides the singularities, in their cyclic order, into two intervals, and two channels overlap if the divisions cross.  For three singularities no two channels overlap, so that only convexity remains, and these functions are, up to sign, the hives of Knutson and Tao, with their honeycombs as subdifferentials \cite{KT99}.

A solution determines a closed polygon of $N$ lattices in $\C((z))^k$ (Section~\ref{sec:objects}).  Kamnitzer attached to such a polygon an integer at each integer point of the dilated simplex, the least order of vanishing in $z$ of the $k\times k$ minors built from the corresponding numbers of vectors in each lattice \cite{Kam07}.  For three lattices he proved that the generic values of these integers label the components, one hive for each, and he conjectured the same for every $N$, with $N$-hives; Goncharov and Shen proved his conjecture \cite{GS}.  We prove, in the chart of $\Gr(k,kN)$ given by ladder matrices, that these values are cyclically convex, so that they carry a honeycomb in every dimension, which is the limit of the solution itself.  We count the components with the Pieri rule, without geometric Satake, and the same chart gives each component a point in closed form.

The paper is organized as follows.  Section~\ref{sec:results} goes from a solution to its polygon and from the polygon to a convex function, characterizes cyclically convex functions by the planar Steinmann relations, states the main theorem in five pieces, Theorems~\ref{thm:A} to~\ref{thm:E}, and reads them in the language of Kapustin and Witten.  Section~\ref{sec:figs} follows one component of $U(3)$ solutions with four adjoint singularities from the solution to the honeycomb and to the positive Grassmannian, and then shows a component for $U(11)$ whose root honeycomb has a cyclohedron as its one maximal cell away from the boundary.  Section~\ref{sec:map} shows how the proof runs, and Section~\ref{sec:history} gives the background and history.  The complete proofs will appear in a longer paper.

\FloatBarrier
\section{The results}\label{sec:results}

\subsection{Objects}\label{sec:objects}  Following a solution along the line, we find its \emph{polygon} $\Lambda=(\Lambda_1,\ldots,\Lambda_N)$: $\Lambda_s$ is the lattice in $\C((z))^k$ of germs of holomorphic parallel sections that stay bounded near the $s$th arc of $\ell$, the one ending at $q_s$, so that the first passes through infinity.  Crossing $q_s$ moves $\Lambda_s$ to $\Lambda_{s+1}$ by a jump of type $\lambda_s$, that is, $\Lambda_{s+1}$ has a basis $z^{\lambda_{s,i}}f_i$ for a basis $f_i$ of $\Lambda_s$, and $\Lambda_{N+1}=\Lambda_1=\C[[z]]^k$.  Physically, the polygon records what a probe travelling parallel to the line of singularities sees: it passes the charges one by one, and at each one the lattice of bounded parallel sections jumps by that charge.

We write $S(\lambda)$ for the space of such closed polygons.  In Kapustin and Witten's terms, its points are the ways in which $N$ 't~Hooft operators of charges $\lambda_s$ can fuse to the identity \cite[Section~10]{KW07}.  Through the bijection of Theorem~\ref{thm:C}(1) between solutions and points of $S(\lambda)$, the components of the monopole moduli space are those of $S(\lambda)$.  We put $d_\lambda=\frac12\sum_s\sum_{i<j}(\lambda_{s,j}-\lambda_{s,i})$, which will be the dimension of every component.

From a polygon we pass to a convex function on a simplex.  We write $k\Delta_{1,N}=\{v\in\R^N_{\ge0}:v_1+\cdots+v_N=k\}$, with lattice points the integer vectors in it.  At a lattice point $v$ of $k\Delta_{1,N}$, let $\varphi_\Lambda(v)$ be the least order of vanishing in $z$ of a wedge product of $v_1$ vectors of $\Lambda_1$, $v_2$ vectors of $\Lambda_2$, and so on, and let $F$ be the largest convex function that is at most $\varphi_\Lambda$ at the lattice points.  This function $\varphi_\Lambda$ is due to Kamnitzer \cite{Kam07}.  For a generic polygon in each component, $F$ belongs to the following class (Theorem~\ref{thm:B}(2)).

\begin{definition}
A continuous function $F$ on $k\Delta_{1,N}$ is \emph{cyclically convex} if it is convex, affine on each region cut out by the hyperplanes $\sum_{i\in U}v_i\in\Z$, $U$ a cyclic interval of $[N]$, and each of its domains of linearity is a polytope whose edges are parallel to vectors $e_i-e_j$, cut out by inequalities $b_U\le\sum_{i\in U}v_i\le c_U$, $U$ a cyclic interval, with integer bounds.  In Murota's discrete convex analysis \cite{Mur96,Mur98,Mur03} the condition on the edges is M-convexity, and the condition on the inequalities is, in the partial sums $v_1+\cdots+v_m$, L$^\natural$-convexity.  Polytopes with the first property are also known as generalized permutohedra \cite{Pos09,PRW08}, those with the second as alcoved polytopes \cite{LP07,EKM25}, \cite[Remark~4.10]{Spe26}, and those with both are the polypositroids of Lam and Postnikov \cite{LP}.  A \emph{cell} of $F$ is a domain of linearity or a face of one; a cell is \emph{maximal} if it has full dimension, and \emph{internal} if it meets the interior.
\end{definition}

For any convex piecewise linear $F$ on $k\Delta_{1,N}$, the \emph{honeycomb} of $F$ is its subdifferential $\partial F$, the map that sends $v$ to the set of slopes of $F$ at $v$, and the \emph{honeycomb bundle} is $E_F=\{(v,w):F(v)+F^*(w)=\langle v,w\rangle\}$, the set of points together with their slopes.

The honeycomb can be seen from two sides.  In the simplex we see the cells of $F$, which subdivide it, and we call this subdivision the root honeycomb.  In the space of slopes, $\R^N/\R\one$ with $\one=(1,\ldots,1)$, we see for each cell $D$ the polyhedron $D^\vee$ of slopes over its relative interior, which is bounded exactly when $D$ is internal, and these polyhedra form the weight honeycomb.

The cells of the function of every polygon are integral M-convex polyhedra in the sense of Murota \cite{Mur03}, that is, generalized permutohedra with integer vertices, in the sense of Postnikov \cite{Pos09}: polytopes all of whose edges are parallel to vectors $e_i-e_j$, and so cut out by inequalities $b_U\le\sum_{i\in U}v_i\le c_U$, one for each subset $U$ of the labels.  When cyclic intervals $U$ suffice, they are the polypositroids above.  The labels of an internal cell $D$ of this kind fall into \emph{parts}, the connected pieces of the graph with an edge $\{i,j\}$ for each edge of $D$ in the direction $e_i-e_j$.  On each part $B$ the sum $v_B=\sum_{i\in B}v_i$ is constant on $D$, and this constant is a positive integer, the \emph{charge} of $B$.  The charges add up to $k$, and when $F$ is cyclically convex the parts form a noncrossing partition of $[N]$, as the connected components of a positroid do \cite{ARW16}.

For a convex $F$ that is affine on each region, cyclic convexity is equivalent to the octahedron relations, three-term tropical Pl\"ucker relations \cite{SS04} which also enter the definition of $N$-hives \cite[Section~4.2]{Kam07}: at every lattice point $u$ of $(k-2)\Delta_{1,N}$ and for $p<q<r<t$,
\[
F(u+e_p+e_r)+F(u+e_q+e_t)=\min\bigl(F(u+e_p+e_q)+F(u+e_r+e_t),\ F(u+e_p+e_t)+F(u+e_q+e_r)\bigr).
\]
The six points in this relation are the vertices of an octahedron.  Three squares pass through its centre, and two of them are planar, the one where $v_p+v_q$ is constant and the one where $v_q+v_r$ is.  The relation says that $F$ bends across at most one of these two, and never across the third.  The equivalence rests on the characterization of the positive tropical Grassmannian by these relations, due to Arkani-Hamed, Lam and Spradlin \cite{ALS21} and to Speyer and Williams \cite{SW21}.  So cyclic convexity is finite and checkable.

The simplex $k\Delta_{1,N}$ is tiled by the unit hypersimplices $a+\Delta_{j,N}$, with $1\le j\le\min(k,N-1)$ and $a\in\Z^N_{\ge0}$ of coordinate sum $k-j$, and each octahedron relation lives in one of these tiles.  A function $F$ as above is therefore cyclically convex exactly when it is convex and its values at the vertices of each tile form a point of the positive tropical Grassmannian of $\Gr(j,N)$.

Cyclic convexity can also be seen locally, in the way the gradient of $F$ jumps.  For a set $U$ of labels we write $\one_U=e_U=\sum_{i\in U}e_i$ and $v_U=\sum_{i\in U}v_i$.  A \emph{channel} is a cyclic interval $U$ of $[N]$, neither empty nor all of $[N]$, and it is the same channel as its complement.  So a channel is a chord $\{p,q\}$ with $1\le p<q\le N$, the one with ends $p$ and $q$ being $U=[p+1,q]$.  Two channels $U$ and $V$ \emph{overlap} if their chords cross, that is, if none of the four sets $U\cap V$, $U\setminus V$, $V\setminus U$ and $[N]\setminus(U\cup V)$ is empty.

To measure the jumps one channel at a time, let $\partial_p$ be the derivative in the direction of the simple affine root $e_p-e_{p+1}$, with $e_{N+1}=e_1$.  It sees the sum $v_U$ only if $p$ is an end of the channel $U$, so that two derivatives $\partial_p$ and $\partial_q$ pick out the one channel with ends $p$ and $q$.  Let $F$ be a continuous function on $k\Delta_{1,N}$ that is affine on each region of the definition above, not necessarily convex.  For $U=[p+1,q]$ we define the \emph{discontinuity} $\Disc_UF$ by
\begin{equation}\label{eq:disc}
-\partial_p\partial_qF=\Disc_UF\,\sum_{m\in\Z}\delta(v_U-m)
\end{equation}
in the interior of $k\Delta_{1,N}$.  The two derivatives vanish away from the hyperplanes $v_U\in\Z$, since $F$ is affine on each region, and when we cross such a hyperplane, in the direction in which $v_U$ grows, the gradient of $F$ jumps by $\Disc_UF\cdot\one_U$.

We take the value $\Disc_UF(x)$ at the points $x$ with $x_U\in\Z$ that lie on no hyperplane of any other channel, or on those of exactly one other channel $V$, which overlaps $U$.  A point of the second kind is a corner of type (a) in Streater's survey \cite[pp.~827--828]{Str75}.  Since $F$ is continuous, its gradients $r_\alpha,r_\beta,r_\gamma,r_\delta$ in the four regions around $x$, in cyclic order, satisfy Steinmann's identity there, $r_\alpha-r_\beta+r_\gamma-r_\delta=0$, so the jump across $U$ is the same on both sides of $V$.

\begin{steinmann}
Let $F$ be a continuous function on $k\Delta_{1,N}$ that is affine on each region.
\begin{enumerate}
\item $F$ is convex if and only if $\Disc_UF\ge0$ for every channel $U$.
\item If $F$ is convex, then $F$ is cyclically convex if and only if $\Disc_UF\cdot\Disc_VF=0$ for all overlapping channels $U$ and $V$.
\end{enumerate}
\end{steinmann}

Only cyclic intervals are channels here, the planar channels in the language of amplitudes.  This is where positivity enters.  The second condition says that where the hyperplanes of two overlapping channels meet, the gradient of $F$ jumps across at most one of them.  The Steinmann relations of quantum field theory \cite{Ste60a,Ste60b,Ara61,Rue61,Str75} say this of an amplitude: it has no double discontinuity in two overlapping channels.  We use them in the form given in \cite{Ear19b}.  One direction of (2) can be seen at once.  If both discontinuities are nonzero at $x$, then $x$ lies in a cell of codimension two on which $v_U$ and $v_V$ are constant.  If its edges were all parallel to vectors $e_i-e_j$, it would have three parts; but then $U$ and $V$ would both be unions of parts, and so would the four nonempty sets above.  The converse is proved in the longer paper.

The discontinuities can be read from the planar basis, one function moved from point to point.  For any number $n$ of labels and a lattice point $\theta$ of $k\Delta_{1,n}$, the planar basis function is $\hh_\theta(v)=\frac1n\sum_{m=1}^n\sigma_m-\min_m\sigma_m$ with $\sigma_m=(v-\theta)_{[1,m]}$ \cite{Ear19b}, and we write $\hh_J=\hh_{e_J}$ for a $k$-subset $J$ of $[n]$.  The vectors $\h_J=(\hh_J(e_I))_I$ form a basis of $\R^{\binom{[n]}k}$, the planar basis \cite{Ear19a,Ear19b}, with a complete proof in \cite{Ear-NLSM}.  Those with $J$ a cyclic interval span the lineality space of vectors $(\langle e_I,w\rangle)_I$.

We take $n=N$.  The average of the sums $\sigma_m$ is affine, so the two derivatives $\partial_p$ and $\partial_q$ remove it, and $-\partial_p\partial_q$ applied to $-\min_m\sigma_m$ gives $\delta(\sigma_p-\sigma_q)$ where the minimum is attained at both $m=p$ and $m=q$.  The full second derivative $\nabla^2\hh$ of a planar basis function was written with delta functions in \cite{Ear19b}, and (\ref{eq:disc}) reads off one entry of it.  Thus if $F=\sum_\theta c_\theta\hh_\theta$, then
\[
\Disc_UF(x)=\sum c_\theta,
\]
the sum over those $\theta$ for which the minimum at $x$ is attained at both ends of the channel.  Each $\hh_\theta$ satisfies the planar Steinmann relations by itself, and the relations say which of these functions can be added.  For $N=3$ no two channels overlap, and an \emph{integral} cyclically convex function, one with integer values at the lattice points, is, up to sign, a hive.

\subsection{Five theorems}  We state the main theorem in five pieces, the dequantization first.

\begin{theorem}[Dequantization]\label{thm:A}
Let $\Lambda$ be the polygon of a solution, with function $F$.  Fix a point $p_s$ above an interior point of the $s$th arc, all at the same $z$, let $H(p_s)$ be the metric there, and let
\[
L_z(w)=\frac{\log\det\Bigl(\sum_{s=1}^N|z|^{-2w_s}H(p_s)^{-1}\Bigr)}{\log|z|^{-2}}\qquad(w\in\R^N).
\]
Then $L_z$ is convex, and there are $c\ge0$ and $\rho\in(0,1)$ such that for $0<|z|<\rho$,
\[
|L_z(w)-F^*(w)|\le\frac{c}{\log|z|^{-2}}\ \text{ for every }w,\qquad |L_z^*(v)-F(v)|\le\frac{c}{\log|z|^{-2}}\ \text{ for every }v\in k\Delta_{1,N}.
\]
Let $V_k=\{v\in\R^N:v_1+\cdots+v_N=k\}$.  The graph of $\nabla L_z$, a smooth Lagrangian submanifold of $T^*V_k$, converges uniformly to the honeycomb bundle $E_F$, a piecewise linear Lagrangian submanifold, with every point of each within $2(2c)^{1/2}(\log|z|^{-2})^{-1/2}$ of the other, measuring $w$ by its representative orthogonal to $\one$.
\end{theorem}

The proof is Cauchy--Binet: up to bounded factors, $\det\sum_s|z|^{-2w_s}H(p_s)^{-1}$ is a sum over the lattice points $v$ of $k\Delta_{1,N}$ of $|z|^{2(\varphi_\Lambda(v)-\langle v,w\rangle)}$, and at scale $h$ this sum becomes the maximum that defines $F^*$.

Theorem~\ref{thm:A} turns every solution into a convex function.  For generic solutions we can say exactly which functions occur, and they tell the components apart.

\pagebreak[4]
\begin{theorem}[Components and honeycombs]\label{thm:B}\leavevmode
\begin{enumerate}
\item Every component of $S(\lambda)$ has dimension $d_\lambda$, and their number is the dimension of the space of invariants in $V_{\lambda_1}\otimes\cdots\otimes V_{\lambda_N}$.
\item On a dense open subset of each component, $F$ is one cyclically convex function with integer values at the lattice points and value $0$ at $ke_1$, and this is a bijection from the components onto these functions with slopes $\lambda_{s,1},\ldots,\lambda_{s,k}$ along each edge $[ke_s,ke_{s+1}]$ of the boundary cycle.
\item At every polygon, the slopes of $F$ along $[ke_s,ke_{s+1}]$ are the entries of $\lambda_s$.
\end{enumerate}
\end{theorem}

The dimension in (1) is a theorem of Haines \cite{Hai03}, which we prove by another route.

\begin{remark}[Two-dimensional faces]  On each two-dimensional face of $k\Delta_{1,N}$, on labels $i<j<l$, the restriction of an integral cyclically convex function is convex across every rhombus, so that its negative is a hive of Knutson and Tao.  There the cells of the restriction and its weight honeycomb are dual complexes of the same dimension, a cell of dimension $d$ dual to one of dimension $2-d$, and the weight honeycomb of the restriction, written in the coordinates $(w_j-w_l,w_l-w_i,w_i-w_j)$, in which its edges point along roots, is up to sign the honeycomb of Knutson and Tao \cite{KT99}.
\end{remark}

\begin{remark}[The weight side]  For cyclically convex $F$, each bounded edge of the weight honeycomb points along a vector $\one_U$, $U$ a cyclic interval: its cell has two parts, which are cyclic intervals since they do not cross.  The map $\delta(w)=(w_1-w_2,\,w_2-w_3,\,\ldots,\,w_N-w_1)$ sends $\one_{[p,q]}$ to the root $e_q-e_{p-1}$, so in these coordinates the edges point along roots, as the edges of the cells do in $v$.  For $N=3$, $\delta$ is the change of coordinates of the previous remark, up to a cyclic relabelling.
\end{remark}

Theorem~\ref{thm:B} is a statement about polygons.  It is one about solutions too, since each polygon in $S(\lambda)$ belongs to exactly one solution.

\begin{theorem}[Solutions and polygons]\label{thm:C}\leavevmode
\begin{enumerate}
\item Two solutions with the same polygon are equal, and every point of $S(\lambda)$ is the polygon of a solution.

\item For a constant vector of the framing of length one, the norm at every point off $\ell$ is at most the norm in the solution of rank one with the same orders along the polygon, with equality at one point if and only if the vector spans a line subbundle preserved by the connection and the Higgs field.
\end{enumerate}
\end{theorem}

No stability condition enters: uniqueness is the maximum principle for two metrics \cite{Don85,Sim88}, and existence is Donaldson's Dirichlet problem \cite{Don92} on an exhaustion, as Mochizuki uses it for monopoles with Dirac singularities \cite[Theorem~2.5 and Section~2.7]{Moc20}, \cite[Proposition~9.4.1]{Moc22}, started from a first metric built from the polygon.  In other geometries, the correspondence between solutions and Hecke modifications that Kapustin and Witten anticipated was proved by Norbury on manifolds with boundary \cite{Nor11}, and by Charbonneau and Hurtubise \cite{CH11}, Mochizuki \cite{Moc22}, and He and Walpuski \cite{HW19}.

The next theorem goes back, from the function to a polygon: write $F$ as a noncrossing tableau, let the tableau put a power of $z$ on each vertical step of a ladder, and the blocks of the ladder matrix are a polygon in the component of $F$ (Figure~\ref{fig:grassmannian}).

\begin{theorem}[Closed form]\label{thm:D}
Let $F$ be integral and cyclically convex with slopes $\lambda_s$, with $F(ke_1)=0$ and the least entry of $\lambda_s$ nonnegative for $2\le s\le N$; adding to $F$ an affine function with integer values at the lattice points always reaches this case, and on the gauge side this is a twist by an abelian monopole: multiplying each $\Lambda_s$ by a power $z^{c_s}$, with $c_1=0$, carries $S(\lambda)$ onto $S(\lambda')$ with $\lambda'_s-\lambda_s$ constant, component to component.  Let $\cA=(A_1,\ldots,A_N)$ be the blocks of $k$ consecutive labels of $[kN]$, with $v_\cA=(v_{A_1},\ldots,v_{A_N})$.  Then $F$ is the function of a noncrossing tableau $J$ \cite{Ear21}, a multiset of pairwise noncrossing $k$-subsets of $[kN]$, its columns, in the sense of \cite{SSW17,PPS10}, whose point of the positive tropical Grassmannian is pulled back from $k\Delta_{1,N}$ up to the lineality space, and whose columns that are cyclic intervals are blocks, and $J$ gives a $k\times kN$ ladder matrix $M(x)$ of real series in $z$ whose blocks form a polygon in the component of $F$.  For every array $x$ of real series with positive leading coefficients and the valuations that $J$ prescribes (Figure~\ref{fig:grassmannian}, up to the shift explained in Section~\ref{sec:figs}),
\[
p_I\bigl(M(x)\bigr)=c_I\,z^{F((e_I)_\cA)}\bigl(1+O(z)\bigr),\qquad c_I>0,\qquad\text{for every $k$-subset }I\subseteq[kN].
\]
The block polygons of these $M(x)$ are Zariski dense in the component of $F$, and at each of them $\varphi_\Lambda=F$.
\end{theorem}

Each minor of $M(x)$ is a sum of monomials with coefficient $+1$, by Lindstr\"om--Gessel--Viennot \cite{Lin73,GV85}, as for the networks of Postnikov \cite{Pos06}, so the leading terms cannot cancel, and the valuations are a point of the positive tropical Grassmannian \cite{SW05}.

Theorem~\ref{thm:A} keeps only the determinant of a sum of matrices.  At an integer slope the sum itself, written in a suitable basis, has a limit, and in this limit the charges of an internal cell appear as dimensions.

\begin{theorem}[Charges as dimensions]\label{thm:E}
At an integer slope $w$, let $\Lambda^w=\sum_sz^{-w_s}\Lambda_s$, and let $W_s(w)$ be the image of $z^{-w_s}\Lambda_s$ in $\Lambda^w/z\Lambda^w$.  Written in a basis of $\Lambda^w$, the hermitian form $\sum_s|z|^{-2w_s}H(p_s)^{-1}$ of Theorem~\ref{thm:A} tends to a positive definite form $\beta_w=\sum_s\beta_s(w)$ on $\Lambda^w/z\Lambda^w$, with $\beta_s(w)$ supported on $W_s(w)$, and $\nabla L_z(w)$ tends to the point with coordinates $\tr(\beta_w^{-1}\beta_s(w))$, in the relative interior of the cell $\partial F^*(w)$.  When that cell is internal,
\[
\Lambda^w/z\Lambda^w=\bigoplus_BW_B(w),\qquad v_B=\dim W_B(w)=\sum_{s\in B}\tr\bigl(\beta_w^{-1}\beta_s(w)\bigr),
\]
over its parts $B$, with $W_B(w)=\sum_{s\in B}W_s(w)$.
\end{theorem}

So an integer read off a polytope, the charge of a part, counts the dimensions of the fibre that a group of singularities carries.

\subsection{In the language of Kapustin and Witten}\label{sec:kw}  In the work of Kapustin and Witten, an 't~Hooft operator of charge $m$ in twisted $\mathcal N=4$ super Yang--Mills theory is a Dirac singularity of that charge, and a static, time-reversal invariant configuration that preserves the twisted supersymmetry solves the Bogomolny equations \cite[Section~6.2, (9.5), (9.12)]{KW07}.  On $I\times C$ they split the equations into a complex equation and a real one \cite[(10.14), (10.15)]{KW07}; a holomorphic parallel frame solves the first, and the equation for $H$ in the introduction is the second.  By the complex equation, the holomorphic bundle is the same along each arc of $\ell$ and changes by a Hecke modification at each operator \cite[Section~9.1]{KW07}, which here is the jump from $\Lambda_s$ to $\Lambda_{s+1}$; their charge $m$ is our $-\lambda_s$, since their modified bundle has the sections $z^{-m_i}s_i$ \cite[p.~136]{KW07}.

Our operators sit at one point $z=0$ of the plane, at heights $q_1<\cdots<q_N$, which is their regime of successive Hecke modifications at one point \cite[p.~165]{KW07}, and the framing makes the polygon start and end at the trivial lattice.  Let $\pi$ be the map that remembers only the total modification, as in \cite[(10.33)]{KW07}, here for $N$ operators.  Then $S(\lambda)$ is the part of its fibre over the trivial modification where every jump has exactly its type $\lambda_s$.  They avoid questions of stability by allowing only gauge transformations that are trivial at one end of $I\times C$ \cite[p.~161]{KW07}; on $\R^3$ the framing fixes the frame at infinity, and no stability condition enters Theorem~\ref{thm:C} either.

In how many ways can the $N$ operators fuse to nothing?  S-duality predicts that the coefficient of $T(0)=1$ in the product $T(-\lambda_1)\cdots T(-\lambda_N)$, in their labels, is the space of invariants \cite[(10.21)--(10.25)]{KW07}.  In their example $T(w)\cdot T(w)=T(2w)\oplus T(0)$, for the gauge group $PSU(2)$, this coefficient is spanned by a harmonic two-form supported near a projective line, the curve that shrinks to a point as the two operators meet \cite[(10.31), pp.~176--177]{KW07}.  For $U(2)$ with charges $(0,1)$ and $(-1,0)$, which differ from theirs by a shift by the centre \cite[pp.~141--142]{KW07}, $S(\lambda)$ is that line, and $d_\lambda=1$.  Theorem~\ref{thm:B}(1) proves the count in general: the number of components of $S(\lambda)$ is the dimension of the space of invariants, and each component has dimension $d_\lambda$, half the dimension $2d_\lambda$ of the space of all $N$ successive modifications \cite[(9.25), (10.4), (10.5)]{KW07}.

The limit gives each component a shape.  By Theorem~\ref{thm:B}(2) the generic solutions of a component have one cyclically convex function $F$, and by Theorem~\ref{thm:A} their weighted log determinants approach $F^*$ at logarithmic scale near $\ell$, while their gradient graphs converge to the honeycomb bundle $E_F$.  The charges of the $N$ operators return as the slopes of $F$ along the edges $[ke_s,ke_{s+1}]$ of the boundary cycle (Theorem~\ref{thm:B}(3)).  Near one operator the bundle splits into $k$ abelian lines \cite[p.~132]{KW07}; at an integer slope whose cell is internal, Theorem~\ref{thm:E} splits the fibre $\Lambda^w/z\Lambda^w$ over the parts of the cell, and a group $B$ of operators carries a summand whose dimension is its charge $v_B$.  Theorem~\ref{thm:D} writes a Zariski dense family of points of each component, configurations of the $N$ successive modifications, in closed form.

\FloatBarrier
\section{From a solution to its honeycomb}\label{sec:figs}

We now follow one component from a solution to its honeycomb.  Take $U(3)$ solutions with four adjoint singularities, that is, $k=3$, $N=4$ and $\lambda_s=(-1,0,1)$ for every $s$.  There are eight components, by Theorem~\ref{thm:B}(1), and the one we follow has the function $F-2$ with
\[
F(v)=\sum_{i=1}^4\max(0,v_i-1)\qquad\text{on }3\Delta_{1,4}.
\]
On each edge of the boundary cycle $F$ takes the values $2,1,1,2$, so its slopes there are $-1,0,1$, the charge at each singularity (Theorem~\ref{thm:B}(3)).  The gradient of $F$ jumps only in the four channels $\{i\}$, no two of which overlap, so $F$ satisfies the planar Steinmann relations.  Up to an affine function, $F=\hh_{2e_1+e_2}+\hh_{2e_2+e_3}+\hh_{2e_3+e_4}+\hh_{2e_4+e_1}$: each planar basis function bends along one wall, and the honeycomb is the superposition of the four.

How does this function come out of a solution?  Figure~\ref{fig:dequant} shows the dequantization itself, on the facet of $3\Delta_{1,4}$ on the labels $1,2,3$.  When only the terms $s=1,2,3$ are kept in $L_z$, its gradient is a smooth map that sends each slope $w$ to a point of the triangle.  This point is an average of the ten lattice points of the triangle, with weights that depend on $w$.  As $z\to0$ the map sharpens: on a whole region of slopes one lattice point takes almost all the weight and the average stays near it, and it passes from one lattice point to the next in a narrow band.  In the limit there is one region for each of the ten lattice points, with the hexagon for the interior one, and the bands become the edges and legs of the weight honeycomb.

\begin{figure}[htbp]
\centering
\includegraphics[width=0.72\textwidth]{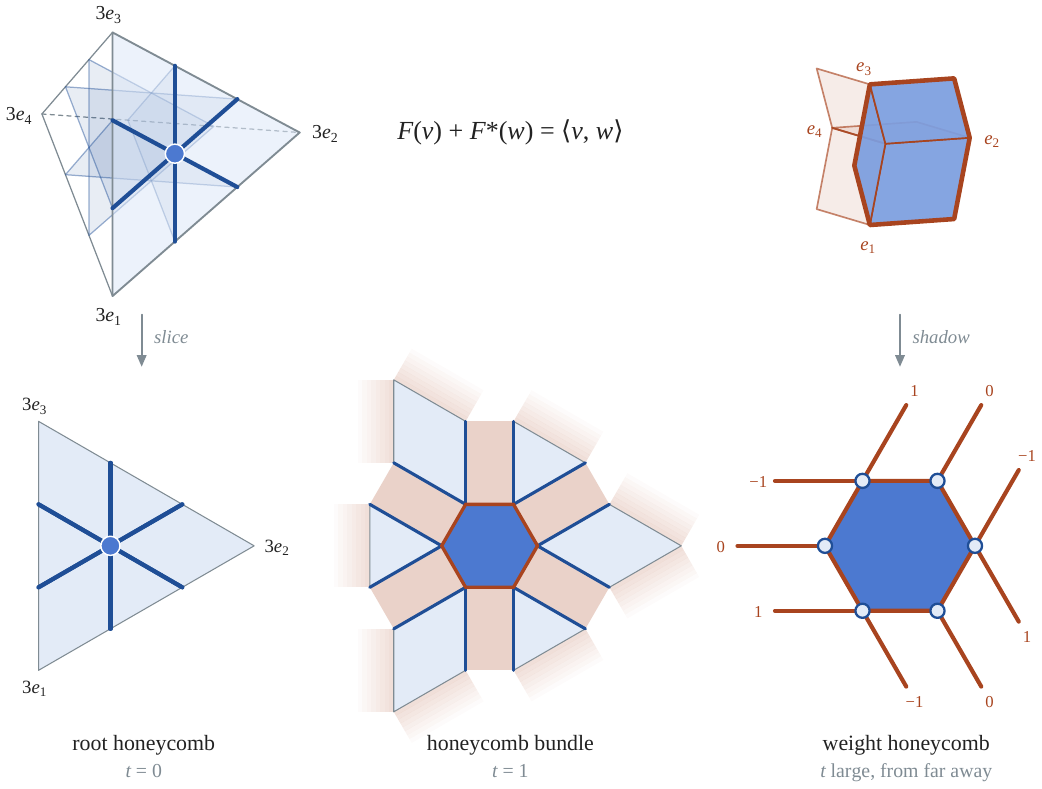}
\caption{One honeycomb becomes the other.  Bottom, the facet of $3\Delta_{1,4}$ on the labels $1,2,3$, drawn three times by the map $(v,w)\mapsto v+tw$ on the pairs of a point and its slope.  At $t=0$ only the walls are seen, and they meet at one point.  As $t$ grows, the cells move apart, each wall opens into a strip, and the point opens into a hexagon.  From far away the cells are points, the strips are edges, each at a right angle to its wall, and the legs carry the charges $-1,0,1$.  Top, the same inside the tetrahedron: the facet is a slice of the root honeycomb, and the hexagon is the shadow of three squares of the weight honeycomb.}
\label{fig:bundle}
\end{figure}

The cells of $F$ form the root honeycomb, and the limit has given us the weight honeycomb.  They are two views of one object, the honeycomb bundle $E_F$, the set of pairs $(v,w)$ with $F(v)+F^*(w)=\langle v,w\rangle$ (Figure~\ref{fig:bundle}).  Over a maximal cell there is a single slope, over a wall an edge of slopes, and over the point where the walls meet a hexagon.  Restricting $F$ to the facet slices the tetrahedron on the root side and casts a shadow on the weight side, since it forgets the coordinate $w_4$.  In $\R^4/\R\one$ the bounded part of the weight honeycomb has the vertices $0$, $e_i$ and $e_i+e_j$, sixteen edges and the six squares $[0,1]e_i+[0,1]e_j$.

\begin{figure}[htbp]
\centering
\includegraphics[width=0.78\textwidth]{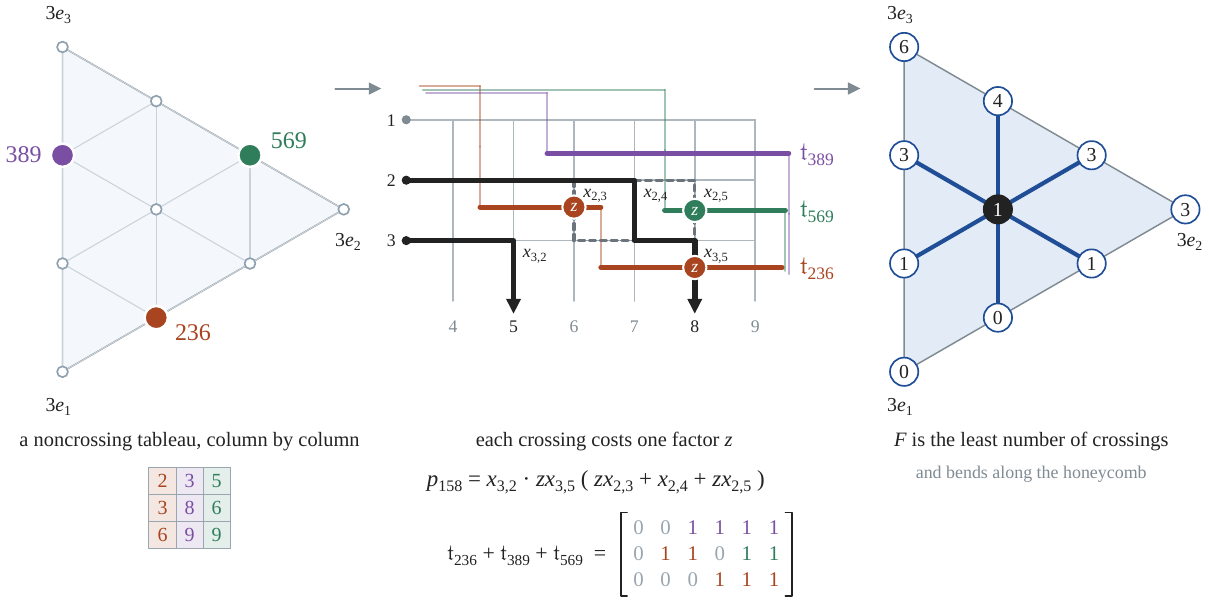}
\caption{How the positive Grassmannian computes a honeycomb.  Left, a component for three singularities is named by a noncrossing tableau, here with the columns $236$, $389$ and $569$.  Each column sits at the lattice point of $3\Delta_{1,3}$ that counts its labels in the blocks $123$, $456$ and $789$.  Middle, the ladder, with a variable $x_{i,j}$ on the $j$th vertical step below row $i$.  Each column $J=a_1a_2a_3$ draws a boundary across it, which passes row $i$ after $a_i-i$ steps.  Let $\mathfrak{t}_J$ be the array with the entry $1$ at each vertical step that this boundary cuts, and $0$ elsewhere.  Then $x_{i,j}$ is multiplied by $z$ to the power of the $(i,j)$ entry of $\mathfrak{t}_{236}+\mathfrak{t}_{389}+\mathfrak{t}_{569}$, the matrix shown, with each entry in the colour of its column.  A Pl\"ucker coordinate of the ladder matrix is a sum over families of disjoint paths.  For the columns $1,5,8$ there are three families; the solid one crosses once and the dashed ones twice, so $p_{158}$ vanishes to order one.  Right, the least number of crossings over the point $v$ is $F(v)$, here $F(1,1,1)=1$, and $F$ bends along the root honeycomb of the facet in Figure~\ref{fig:bundle}.}
\label{fig:grassmannian}
\end{figure}

\begin{figure}[htbp]
\centering
\includegraphics[width=0.66\textwidth]{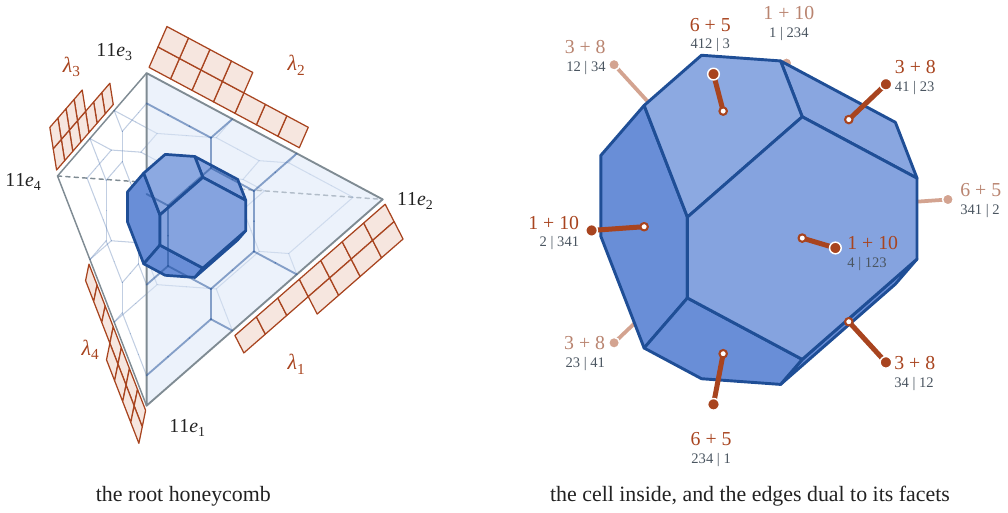}
\caption{Four singularities of $U(11)$, each with the charge $(-1^4,0^3,1^4)$.  Left, on each edge of the boundary cycle lies the Young diagram of the charge there, with one row for each unit step, as long as the slope of $F$ plus one, so that its two columns end at $4$ and $7$, where the walls of the honeycomb reach the edge.  The charges fix the honeycomb only along these edges, and $237$ components share them, the dimension of the space of invariants in the tensor product of the four representations.  In this one a cell deep inside never meets the boundary: a cyclohedron.  Right, the same cell enlarged, with its twelve facets and their dual edges, at right angles.  Each divides the singularities into two groups, and the total charge $11$ with them.}
\label{fig:cyclohedron}
\end{figure}

The same function can be found without the metric, by counting crossings.  Figure~\ref{fig:grassmannian} does this on the facet, from the positive Grassmannian, as in Theorem~\ref{thm:D}.  Every minor of the ladder matrix is a sum of monomials with positive coefficients, one for each family of disjoint paths, so nothing cancels, and the order of vanishing of a minor is the least number of crossings.

In the figure the facet is a problem of its own, with three adjoint singularities, so that the ladder matrix is $3\times9$.  Its first block is the identity, so only the columns $4,\ldots,9$ are drawn.  The columns $236$, $569$ and $389$ of the noncrossing tableau sit at the lattice points $2e_1+e_2$, $2e_2+e_3$ and $2e_3+e_1$ of the planar basis expansion on this facet.  An affine function has been added to $F$, so that $F$ vanishes at $3e_1$ and its slopes along the first two edges of the boundary cycle are $0,1,2$; this is the normalization of Theorem~\ref{thm:D} with the second and third blocks multiplied by $z^3$, so that only nonnegative powers of $z$ appear.

In this example every maximal cell of $F$ meets the boundary of the simplex.  A honeycomb can also have structure far from the boundary data.  In Figure~\ref{fig:cyclohedron} we have $k=11$, $N=4$ and $\lambda_s=(-1^4,0^3,1^4)$ for every $s$, and $F$ has exactly one maximal cell that does not meet the boundary, the cyclohedron $C=\{1\le v_i\le5,\ 3\le v_i+v_{i+1}\le8\}$ \cite{BT94,CD06}.  Each proper face of $C$ is an internal cell with its parts and charges.  On each of the twelve facets the four labels fall into two parts, a cyclic interval and its complement, with charges $1$ and $10$, $3$ and $8$, or $6$ and $5$.  The channels $\{1,2\}$ and $\{2,3\}$ overlap, and their facets never meet, as the planar Steinmann relations require.  After the shift of Theorem~\ref{thm:D}, this component has an $11\times44$ ladder matrix, too large to print, and the honeycomb shows the whole of it.

\section{How the proof runs}\label{sec:map}

\begin{figure}[htbp]
\centering
\includegraphics[width=0.6\textwidth]{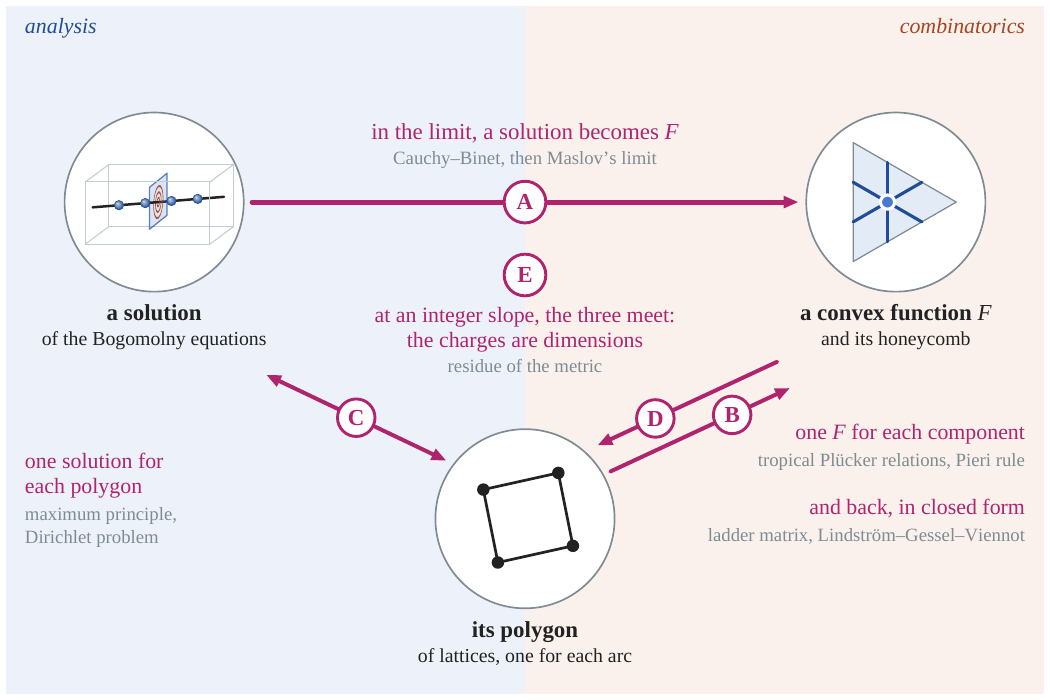}
\caption{The five theorems join three objects.  In the limit a solution becomes a convex function (Theorem~\ref{thm:A}).  The limit can be read from the polygon alone: the analysis turns a solution into its polygon and back (Theorem~\ref{thm:C}), and the combinatorics turns polygons into convex functions and back (Theorems~\ref{thm:B} and~\ref{thm:D}), without ever seeing a metric.  At an integer slope the metric, the polygon and the function are seen together (Theorem~\ref{thm:E}).}
\label{fig:triangle}
\end{figure}

\begin{figure}[htbp]
\centering
\includegraphics[width=0.72\textwidth]{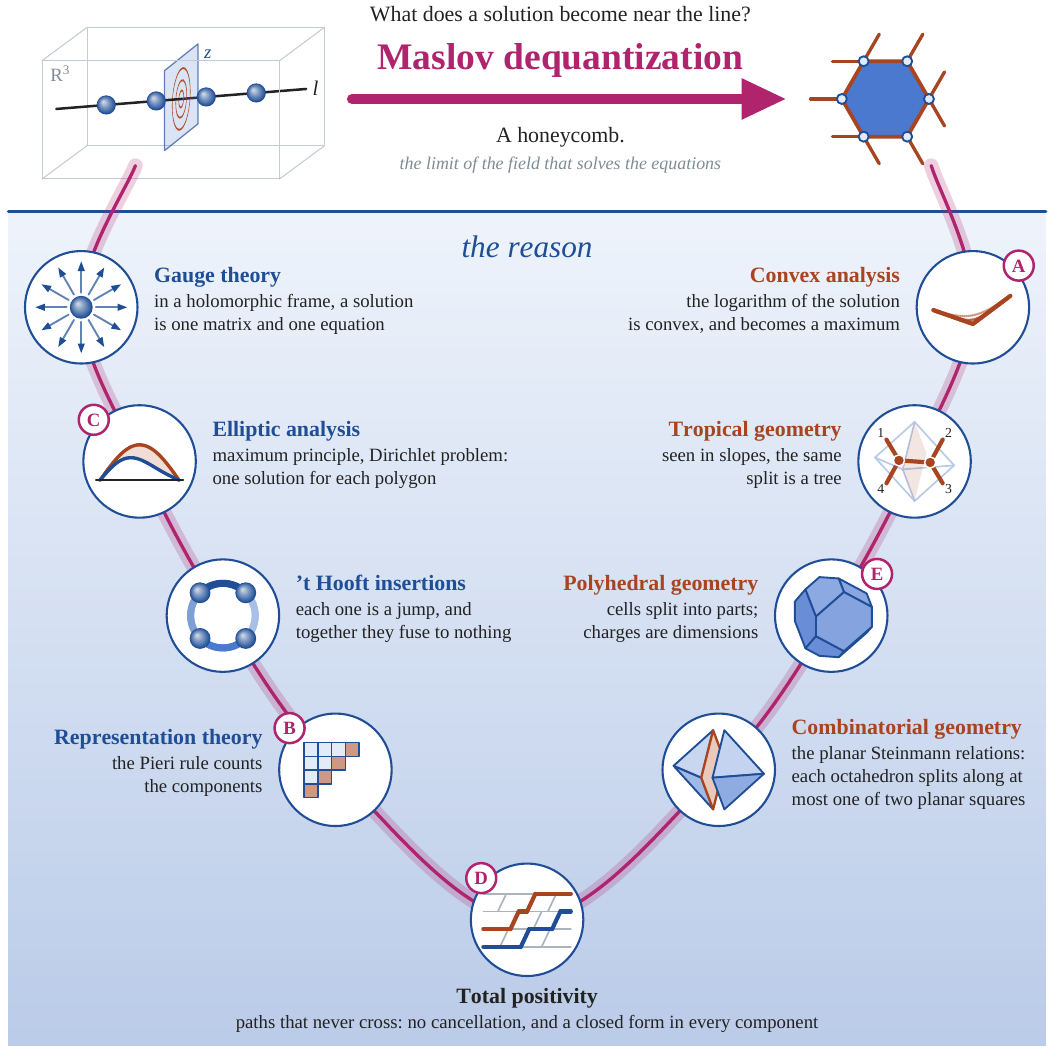}
\caption{How the proof runs.  On the surface, Maslov dequantization: near the line, a solution of the equations becomes a honeycomb.  The reason goes down through the analysis of the equations to the positive Grassmannian, and it comes back up through the geometry of convex functions to the solution itself.  Each letter marks the field where that theorem is won.}
\label{fig:map}
\end{figure}

The five theorems join a solution, its polygon and a convex function (Figure~\ref{fig:triangle}).  The proof goes from the solution to the function by a long way around, down to positivity and up again (Figure~\ref{fig:map}).  In a holomorphic parallel frame a solution is one matrix with one equation, and by the maximum principle and the Dirichlet problem there is exactly one solution for each polygon (Theorem~\ref{thm:C}).  Each singularity makes the polygon jump, and together the jumps lead back to the lattice where they began.  The components of the space of such polygons are counted by the Pieri rule (Theorem~\ref{thm:B}).  At the bottom is total positivity: every component contains the polygons of its ladder matrices, whose minors are sums over families of paths that never cross.  Nothing can cancel, so the orders of vanishing of the minors are the values of $F$ (Theorem~\ref{thm:D}).

From there the way up is through the geometry of $F$.  A sum of two positive terms vanishes to the lower of their two orders, so the three-term Pl\"ucker relations between the minors become the octahedron relations for $F$.  Each octahedron splits along at most one of its two planar squares, the planar Steinmann relations once more.  The cells of $F$ split into parts, and their charges are dimensions (Theorem~\ref{thm:E}).  Seen in slopes, the split of an octahedron is a tropical line, a tree with four legs, and its inner edge is the jump of the gradient across the channel.  Finally, the logarithm of the determinant is convex and becomes a maximum, and we have returned to the solution (Theorem~\ref{thm:A}).

\section{Background and history}\label{sec:history}

Five lines of work meet in this paper, and the oldest of them began a hundred years ago.  They grew up apart, each with its own question.

\emph{Magnetic charge.}  Dirac showed in 1931 that quantum mechanics allows a magnetic pole, provided that its charge is quantized \cite{Dir31}.  In 1974 't~Hooft and Polyakov found smooth magnetic monopoles in non-abelian gauge theory \cite{tHo74,Pol74}, and Bogomolny found the first-order equations of those of least energy \cite{Bog76}.  Goddard, Nuyts and Olive recognized that the magnetic charges of a gauge group are the weights of a second, dual group \cite{GNO77}, and Montonen and Olive conjectured that the two groups can trade places, electric charge for magnetic \cite{MO77}.  For $U(k)$, which is its own dual, this is why the charges $\lambda_s$ are highest weights.  Hitchin turned a monopole into a holomorphic bundle on the space of oriented lines of $\R^3$, and constructed monopoles from curves in it \cite{Hit82,Hit83}, Nahm constructed them from a system of ordinary differential equations \cite{Nah83}, and Donaldson classified those of $SU(2)$ by rational maps \cite{Don84}.  't~Hooft had meanwhile introduced the operators that now carry his name, in the study of confinement \cite{tHo78}.  Kronheimer related monopoles with Dirac singularities to instantons on Taub--NUT spaces \cite{Kro85}, and Cherkis and Kapustin studied them through gauge theories in three dimensions \cite{CK98}.  In the work of Kapustin and Witten a Dirac singularity is an 't~Hooft operator, a product of operators is a sequence of Hecke modifications, and the exchange of the two groups becomes the geometric Langlands correspondence \cite{KW07} (Subsection~\ref{sec:kw}).

\emph{Channels.}  A channel of a scattering process is a division of the particles into two groups, and it carries the momentum that flows from one group to the other.  Around 1960, Steinmann, Araki and Ruelle studied the retarded functions of axiomatic quantum field theory in momentum space \cite{Ste60a,Ste60b,Ara61,Rue61,Str75}.  These functions are distinguished by the signs of the sums of subsets of the energies, one sum for each channel, and the relations that Steinmann found among them concern pairs of overlapping channels.  I read the papers of Araki and Ruelle as a graduate student, and what stayed with me was a picture in Streater's survey, two walls crossing at a corner with four regions around it \cite[p.~827]{Str75}.  In my first paper the continuity relations of that theory constrain vector spaces attached to generalized permutohedra \cite{Ear16}, and in the kinematic space the poles in the different channels gave a family of polyhedra with the face lattice of the permutohedron \cite{Ear24}.  For the amplitudes of \cite{CEGM19} the Steinmann relations became a criterion: two positroid subdivisions have a common refinement into positroid polytopes exactly when their curvatures satisfy the Steinmann relations on the second hypersimplicial faces \cite{Ear19b}.  In joint work with Cachazo, the two cuts of the octahedron are the $s$ and $t$ channels \cite{CE24}.  These amplitudes also have factorization channels of their own, where several poles are taken at once \cite{Ear22f}, and with K\"uhne and Monin we proved that a sum of alcoved polytopes is alcoved exactly when each pair of them has an alcoved sum, which extends the relations from poles to polytopes \cite{EKM25}.  In all of these the relations compare two things: two poles, two subdivisions, two polytopes.  In the planar Steinmann relations they are read from one function, at one point at a time: a channel is a chord, a discontinuity is two derivatives in the directions of simple affine roots, and discontinuities in overlapping channels never occur together.

\emph{Twistor space and the positive Grassmannian.}  Penrose introduced twistors in 1967 \cite{Pen67}.  In 2003 Witten observed that the tree amplitudes of Yang--Mills theory are supported on holomorphic curves in twistor space, and explained this by a string theory there \cite{Wit04}, and Roiban, Spradlin and Volovich used it to turn the sum over Feynman diagrams into a sum over the solutions of a system of algebraic equations \cite{RSV04}.  Arkani-Hamed, Cachazo, Cheung and Kaplan then found the leading singularities of the amplitudes as residues of an integral over the Grassmannian of $k$-planes in $n$ dimensions \cite{ACCK10b}.  The positive part of the Grassmannian had by then a history of its own.  Lusztig had extended total positivity from matrices to reductive groups, with a passage from positive functions of a parameter to piecewise linear maps of their exponents \cite{Lus94}, and Postnikov had decomposed the totally nonnegative Grassmannian into positroid cells, indexed by plabic graphs \cite{Pos06}.  The two histories met in 2012 \cite{ABCGPT16}.  The scattering equations of Cachazo, He and Yuan \cite{CHY14}, again a sum over the solutions of algebraic equations, their generalization from the projective line to $\Gr(k,n)$ \cite{CEGM19}, and the positive geometry of kinematic space found by Arkani-Hamed, Bai, He and Yan \cite{ABHY18} then brought in the tropical Grassmannian, whose positive part has since been studied as a space of kinematics \cite{CE21,CE24,EPS25,EGPSY25}.

\emph{Intertwiners.}  What are the possible eigenvalues of a sum of Hermitian matrices, when the eigenvalues of each are given?  Horn conjectured the answer in 1962 \cite{Hor62}.  Klyachko related the problem to tensor products of representations through stable bundles on the projective plane \cite{Kly98}, and Knutson and Tao completed the proof with honeycombs and hives, which count intertwiners \cite{KT99,Buc00,KT01}; with Woodward they found which inequalities are needed \cite{KTW04}.  Quantum field theory came to intertwiners from another side.  After his first topological quantum field theory \cite{Wit88}, Witten found the Jones polynomial in Chern--Simons theory, where the states on a sphere with $N$ charges are, at large level, the invariants of the tensor product of their representations \cite{Wit89}, and he later related the fusion of $U(k)$ representations to the cohomology of the Grassmannian \cite{Wit95}.  In the geometric Satake correspondence the same invariants have a basis of components of a space of polygons of lattices \cite{MV07,Hai03}.  Speyer obtained hives and honeycombs from determinants of sums of positive matrices, the honeycombs as tropical limits of Vinnikov curves \cite{Spe05}, and this inspired the function with which Kamnitzer labelled the components, by hives for three lattices and conjecturally by $N$-hives for every $N$ \cite{Kam07}; Goncharov and Shen proved his conjecture \cite{GS}.

\emph{Dequantization.}  Schr\"odinger came to his equation in 1926 from the Hamilton--Jacobi equation, by writing the action as the logarithm of a wave function \cite{Sch26}, and Hopf solved a nonlinear model of fluid motion by the same substitution \cite{Hop50}.  When Planck's constant tends to zero one returns to the Hamilton--Jacobi equation, and there, in 1986, Maslov found a superposition principle: this equation is not linear, but it becomes linear when addition is replaced by the maximum and multiplication by addition, and the Legendre transform then takes the place of the Fourier transform \cite{Mas86,Mas87,LM98,Lit07}.  Convex piecewise linear functions had also appeared elsewhere.  Viro had used them since 1979 to glue real algebraic varieties from simple pieces \cite{Vir79,Vir06}, and in 2000 he recognized his patchworking as Maslov's limit \cite{Vir01}.  Dress and Wenzel defined valuated matroids \cite{DW92}, and Murota extended them from zero-one vectors to all integer vectors \cite{Mur96}.  This became his discrete convex analysis, with two kinds of convex functions, M-convex and L-convex, exchanged by the Legendre transform \cite{Mur98}.  A cyclically convex function $F$ is M-convex and its transform $F^*$ is L-convex, and their domains of linearity are the root honeycomb and the weight honeycomb.  Br\"and\'en and Huh proved that the tropicalizations of their Lorentzian polynomials are exactly the M-convex functions \cite{BH20}, and the determinant in Theorem~\ref{thm:A} is a Lorentzian polynomial in the variables $|z|^{-2w_s}$.  In algebraic geometry, the amoebas of Gelfand, Kapranov and Zelevinsky \cite{GKZ94} converge to tropical hypersurfaces, Passare and Rullg\aa rd related amoebas to subdivisions of the Newton polytope \cite{PR04}, and Mikhalkin counted curves with their tropical limits \cite{Mik05}.  Speyer and Sturmfels took the limit to the Grassmannian \cite{SS04}, and Speyer and Williams to its positive part \cite{SW05}, which is cut out by the three-term tropical Pl\"ucker relations \cite{ALS21,SW21}.  We say Maslov dequantization rather than tropicalization because Maslov's limit began with differential equations, as ours does.

\emph{Positive geometry.}  A sixth line runs beside these five.  In 2013 Arkani-Hamed and Trnka introduced the amplituhedron, whose canonical form is the integrand of the scattering amplitudes of planar $\mathcal N=4$ super Yang--Mills theory \cite{AT14}.  In 2017 Arkani-Hamed, Bai and Lam defined positive geometries, spaces with a differential form whose residue along each boundary is again the form of that boundary \cite{ABL17}, and Arkani-Hamed, Bai, He and Yan found the amplitudes of a cubic scalar theory in an associahedron \cite{ABHY18}.  The subject has since become a field of its own, described by Lam \cite{Lam25} and by Ranestad, Sturmfels and Telen \cite{RST25}, with a foundation in Hodge theory due to Brown and Dupont \cite{BD25} and with examples such as the moduli spaces of del Pezzo surfaces \cite{EGPSY25}.  A limit appears there as well: Arkani-Hamed, He and Lam obtain the canonical form of a polytope as the limit of a string integral, whose saddle point equations are the scattering equations \cite{AHL21,CHY14}.  The piecewise linear function that governs this limit is the support function of a single polytope, linear on the cones of its normal fan, so all of its walls pass through one point.  In this paper the Bogomolny equations take the place of the scattering equations.  The orders of vanishing of their solutions survive in the limit, and in place of one polytope there is a whole polyhedral complex, the honeycomb.

\emph{This paper.}  The geometry came first.  In my thesis the dilated simplex is tiled by unit hypersimplices, which turns Worpitzky's identity into an isomorphism of representations of the symmetric group \cite{Thesis16,Ear16}, and this is the tiling of Section~\ref{sec:objects}.  In 2018 I found that the honeycomb tessellation of space by permutohedra is locally a Minkowski sum of two-dimensional honeycombs \cite{Ear18}.  In 2019 one piecewise linear function, moved from vertex to vertex of a hypersimplex, gave matroid subdivisions and then the planar basis \cite{Ear19a,Ear19b}, and with weights it gave the points of the positive tropical Grassmannian \cite{Ear20}.  Noncrossing tableaux and the noncrossing fan followed \cite{Ear21}, built on the noncrossing complex of Santos, Stump and Welker and of Petersen, Pylyavskyy and Speyer \cite{SSW17,PPS10}.  Here that same function moves over the lattice points of the dilated simplex, and the honeycomb of Section~\ref{sec:figs} is a superposition of four of its translates.

The equation came last.  In the limit of Theorem~\ref{thm:A} the lines above meet in one convex function $F$.  The magnetic charges are its slopes along the boundary.  Its gradient never jumps in two overlapping channels at one point.  The positive Grassmannian gives, in closed form, a Zariski dense family of the solutions behind it.  There is one such function for each intertwiner in a basis.  And $F$ is what Maslov's limit leaves of a solution of the Bogomolny equations.

\subsection*{Acknowledgements}  I am deeply grateful to Freddy Cachazo, my friend and collaborator since 2018.  We met in a very beautiful circle of ideas, started emailing and talking, and this work grew out of those conversations.  The writing began in September 2026 at the Perimeter Institute, where he hosted me.  I thank Nima Arkani-Hamed for sharing his vision of how combinatorics, geometry and physics meet, which shaped this work, and for his support over many years.  I thank Bernd Sturmfels for his support over many years and for many conversations on tropical geometry, in Leipzig and since.  I am grateful to the Institute for Advanced Study and UQAM for their hospitality during the writing of this paper.  This work rests on results that I have been publishing since 2016.  They had spread so far that I could no longer grasp them all at once.  Working with Claude (Anthropic) let me hold whole fields side by side and see where they meet.  Claude also helped me search the literature, test conjectures, work out and check proofs, and draft the text.  The direction, the central ideas and the judgments are mine, and I take responsibility for every claim.

\bibliographystyle{amsplain}
\bibliography{announcement_2026-12-22p}

\end{document}